# Understanding Business Values and Challenges to Design an Innovative Agentic AI Solution in FinTech Data Governance

**Rafsun Sheikh and Shah J Miah**

Newcastle Business School, The University of Newcastle, NSW, Australia
Email(s): mdrafsun.sheikh@uon.edu.au; shah.miah@newcastle.edu.au

**Abstract**

The shift from reactive Generative AI models to autonomous Agentic AI offers a fundamental change in Information Systems practice. This is also adopted in high-stakes Financial Risk Compliance operations that face significant sociotechnical and algorithmic vulnerabilities. Current FinTech workflows and isolated single-agent models struggle to handle the strong emergence and generative novelty in multi-agent ecosystems, leading to a notable attribution gap regarding legal liability and epistemic authority. Using an enhanced Design Science Research approach this study designs a new adaptive tri-agent agentic AI artefact featuring unique complexity-based routing model that stochastically switches internal capabilities between specialized agents, managed by a Multi-Agent Reinforcement Learning.

Empirical results from automated evaluations and industry workshops show the artefact achieves a 96% reduction in computational inference costs compared to monolithic models (a result first reported in Sheikh & Miah, 2026). The study also addresses technostress by formalizing a deliberate redesign of the human-AI configuration through agent-specific Key Performance Indicators and Standard Operating Procedures.

## 1. Introduction

The landscape of artificial intelligence (AI) has been undergoing a paradigm shift from passive, reactive generative models to highly autonomous, goal-directed intelligent systems design. One of the most vital AI trends on the top of this is known as Agentic AI (Abou Ali et al., 2025). Generative AI (GenAI) has evolved from early rule-based symbolic logic and statistical machine learning (ML) to sophisticated deep learning (DL) systems that influence various solution mechanisms (e.g. transformer architectures) that are to deal with complex data patterns for generating industrial decision-making novel content (Patel et al., 2025). Many recent studies introduce these models that have advanced beyond simple content generation to demonstrate complex reasoning and chain-of-thought AI capabilities, such as for allowing them to systematically break down intricate problems into logical multi-step sequences for autonomous problem-solving (Zhang et al., 2026).

While traditional GenAI solution models as stateless pipelines that generate content solely in response to explicit human prompts, Agentic AI brings a dynamic architecture characterized by multi-step planning, persistent memory, and collaborative tool usage in industries use (Dwivedi et al., 2026). This evolution is further accelerated by the emergence of Large Action Models (LAMs), which seek to integrate the deep reasoning capabilities of Large Language Models (LLMs) from GenAI models with the execution capabilities of autonomous agents, permitting intelligent, independent action across digital ecosystems (Storey et al., 2025). This implies that advancement in this sub-domain indicates a significant value for modern industrial operational or data management researchers.

Along the side, at the core of this transition are to design AI agents, defined as software programs capable of perceiving their environment, reasoning, and acting autonomously to follow users’ instructions (Pan et al., 2025). By utilizing adaptive learning, real-time environmental input, and advanced industrial decision-making frameworks, these sophisticated systems go beyond simple automation. They can be trained to act as intelligent assistants to human decision-makers, augmenting human cognitive reasoning or even serving as a decision-maker in remote, off-grid, and dangerous environments (Pan et al., 2025).

This shared cognitive-responsibility architecture with agentic AI promises significant productivity gains, offering the potential for end-to-end business process automation and scalable decision support, and has the capacity to revolutionize organizational efficiency. (Dwivedi et al., 2026). For instance, Financial Technology (FinTech) industries operate in a highly complex, strictly regulated environment, making robust Financial Risk Compliance (FRC) management a critical operational necessity (Yordanova & Hristozov, 2025). To comply with evolving economic laws, data protection standards, and industry-specific regulations, these industries must continuously maintain compliance with global and national financial regulations (Nadella et al., 2025). This requirement forces to handle vast amounts of unstructured, dynamic regulatory data, including complex legal statutes, compliance guidelines, and enforcement actions from various national and international regulatory bodies, creating a highly labor-intensive, time-consuming burden for human compliance officers (Novelli et al., 2024).

To address this operational issues , this paper seeks to extend human and organizational capabilities by creating innovative Information Systems (IS) artifacts that solve complex, real-world problems while advancing theoretical development. Since FinTech industries are increasingly seeking computational intelligence (Patel et al., 2025), existing AI approaches are fragmented in terms of both risk coverage and methodological integration. We focus to enable a holistic view of industry’s compliance posture, existing approaches focus heavily on single-task optimization, such as credit card fraud detection, market volatility prediction, or specific smart contract vulnerabilities (Yordanova & Hristozov, 2025).

We propose a new approach that differs from existing approaches to address a number of issues. Current approaches mainly rely on static, single-agent AI models (Li et al., 2026). These AI agents execute only narrow, well-scoped tasks in isolation and lack the capacity to interact with other agents (Dwivedi et al., 2026), as well as lack adaptive feedback loops and rely on static training data (Alla, 2026). These models are fragmented and fail to capture the holistic, interconnected nature of financial regulations (Yordanova & Hristozov, 2025).

Current legal and governance frameworks are completely unprepared for the emergent, stochastic behavior of multi-agent systems. Traditional regulatory models are built on principles of direct causation and human intent, which are directly challenged by the diffuse and opaque nature of neural generative architectures (Abou Ali et al., 2025). For example, adapting existing non-contractual civil liability rules to address the emerging autonomy and complex multi-dimensional risks of Generative AI remains a highly unresolved and debated legislative challenge (Novelli et al., 2024). Because tracing the exact locus of control or the root cause of a failure across multiple interacting agents is nearly impossible, industries are left highly vulnerable to unpredictable error cascades (Patel et al., 2025).

In FinTech industries, this ambiguity severely complicates regulatory compliance and legal liability. Financial industries operate under strict mandates for auditability, transparency, and risk reporting. Therefore, the inability to verify the decision logic of autonomous agents introduces unacceptable compliance risks (Dennis et al., 2016). If a multi-agent system hallucinates a regulatory interpretation or executes a biased compliance check, the lack of clear accountability makes it impossible to determine whether the fault lies with the data, the specific agent, the system orchestrator, or the human supervisor (Bommarito et al., 2025). Consequently, a critical gap in research approaches is mainly to conceptualise robust active solution that can close this attribution gap(Abou Ali et al., 2025).

To address the interlinked sociotechnical and economic challenges, employing a Design Science Research (DSR) methodology (Hevner et al., 2004), our study formulates a set of prescriptive design principles and instantiates a novel, distributed Agentic AI solution (Gregor et al., 2020). By employing a multi-agent architecture in which distinct, specialized agents collaborate within a governed environment, this artifact moves beyond traditional, isolated AI models to provide comprehensive decision support tailored to the dynamic landscape of FRC.

However, resolving technical hurdles alone is insufficient to generate measurable business value; industries must also overcome the productivity paradox triggered by AI integration complexities (Tutuncuoglu, 2024). Therefore, the study explicitly emphasizes process redesign to complement the technical deployment of Agentic AI. The study posits that redefining the *Human-AI Configuration* is a prerequisite for safely embedding autonomous agents into high-stakes workflows (Pan et al., 2025). By equipping the system with transparent, traceable reference provenance, the study provides human compliance officers with the necessary cues to quickly identify sub-optimal AI performance and intervene appropriately. Ultimately, this sociotechnical approach bridges the trust gap (Alharbi et al., 2026), manages the emotional toll of potential job displacement, and ensures that the integration of Agentic AI translates into tangible organizational efficiency and value.

To systematically explore the transformative potential of multi-agent architectures, this study is guided by a central overarching research question. The research question seeks to bridge the gap between the computational capabilities of autonomous systems and the rigorous sociotechnical requirements of the financial sector (Storey et al., 2025).

Research Question (RQ): *How does the implementation of innovative agentic AI solutions in FinTech data governance impact business value, and what are the associated technical, ethical, security, and socio-economic challenges?*

To operationalize this overarching inquiry, the research is further divided into two targeted sub-questions.

Sub-RQ 1: *What are the specific implications of agentic AI on business value, particularly regarding operational efficiency, cost reduction, and decision-making accuracy in FRC management?*

Sub-RQ 2: *How can FinTech industries effectively address and mitigate the critical technical, security, ethical, and socio-economic challenges introduced by agentic AI?*

The remainder of this paper is structured as follows. Section 2 reviews the relevant background literature concerning Agentic AI, FRC management, Generative Sociotechnical Systems Theory, and AI agents’ research agenda. Section 3 details the research methodology utilized in this study. Section 4 then provides the specific technical details and specifications of the Agentic AI design architecture. Section 5 presents the results of the artifact evaluation, detailing both the qualitative assessments and the quantitative findings gathered from the industry workshop. Section 6 discusses the theoretical and practical implications of these findings, directly addresses the research questions, and acknowledges the study's limitations. Finally, Section 7 concludes the study and outlines promising directions for future research.

# 2. Study background

## 2.1 Latest Agentic AI solutions

The AI landscape has traditionally been defined by automation and predictive analytics. Recently, the rise of LLMs and transformer architectures marked the beginning of the GenAI era (Yigit et al., 2025). While highly capable of producing novel, multimodal content such as text, images, and code, traditional GenAI is fundamentally reactive and prompt-dependent (Shinkle et al., 2026). These foundational models are stateless pipelines that produce artifacts only from human inputs, and sometimes they lack persistent goals, internal states, and the ability to adapt or execute multi-step plans (El Baz et al., 2026).

The IS domain witnessed the development of AI Agents, which bridge the gap between passive content generation and active task execution. An AI Agent is a self-contained, autonomous software designed for goal-directed tasks within a dynamic IT environment (Sapkota et al., 2026). Augmenting LLMs with external tools such as APIs, calculators, and search engines enables AI Agents to overcome the limitations of traditional GenAI models. They have a continuous *sense-plan-act* loop for real-time information retrieval, result evaluation, and completion of targeted tasks with minimal human input (He et al., 2024). Single AI Agents show high autonomy in specific tasks but struggle with complex, interdependent workflows due to single-step reasoning and limited context windows (Zhang et al., 2021).

Consequently, the cutting edge of current IS research has shifted toward a new paradigm called *Agentic AI*. Agentic AI moves beyond isolated, single-agent tools to the orchestration of complex, multi-agent ecosystems (Abou Ali et al., 2025). Agentic AI systems comprise multiple specialized AI agents that work together via communication, shared memory, and role assignment to achieve high-level goals. In this framework, an orchestrator (often an LLM itself) functions as a central context manager that independently breaks complex goals into actionable subtasks, assigns specialized AI agents as planners, retrievers, and evaluators, and adjusts strategies based on ongoing environmental feedback. Modern Agentic AI achieves autonomy not through hard-coded symbolic logic but through stochastic generation and communication, and data sharing among a network of LLMs connected to external tools and services.

A significant trend in recent IS research is the move away from monolithic, task-specific AI toward hierarchical and multi-agent architectures. A multi-agent approach can outperform monolithic baselines by breaking down complex tasks, such as translating informal team dialogue into structured project governance artifacts into manageable, stateful workflows (Doropoulos et al., 2026). Specialized agents coordinate through handoff and cueing mechanisms to achieve complex goals, highlighting that performance is driven by model size, verbosity, and prompt specificity (Khamis, 2025). In the financial sector, agentic AI is transforming decision-making and operational agility. These systems go beyond cost-cutting to provide active risk management and personalized customer experiences (Paleti, 2024). This change is reflected in a study (Chen, 2025) that predicts a *human-AI* approach in which autonomous systems handle investment decisions and compliance tasks independently, transforming the operational model of asset management firms. In parallel, the legal domain is seeing similar gains in efficiency. Significant improvements in document processing timing and reductions in costs are observed, validating the transformative potential of agentic frameworks in high-stakes, document-heavy legal environments (Raju et al., 2025).

## 2.2 Agentic AI in FinTech Data Governance

The shift from conventional GenAI to agentic AI systems represents a fundamental transformation in financial industries (e.g. for data governance). The adoption has shifted from passive automation to autonomous, goal-oriented systems that undertake significant decision-making authority. These agentic AI systems function as catalysts for innovation, providing adaptive, context-aware financial services across domains such as trading, fraud detection, and regulatory oversight.

High-quality agentic AI solutions in FinTech depend on advanced architectures that support governance, transparency, and decision-making. Multimodal data fusion frameworks such as *SAIFIN* deploy specialized agents, including market, news, and satellite Agents, coordinated through LLM orchestration (Garinei et al., 2026). By combining traditional market data with satellite-derived environmental indicators, this architecture produces coherent, explainable algorithmic trading recommendations. Similarly, heterogeneous agent collaboration has proven effective. The *HAD-Finance* model implements a heterogeneous-agent discussion framework in which specialized agents collaborate to evaluate financial metrics, such as price-to-earnings ratios and cash flow stability (Minh Huong To & Binh Minh Tran, 2026). This multi-agent system offers personalized investment advice that outperforms traditional rule-based robo-advisors in both accuracy and transparency. Synergistic learning techniques are advancing adaptable trading decisions by combining Multi-Agent Reinforcement Learning (MARL) with Explainable AI (XAI) within AI agents, enabling them to both compete and collaborate within financial ecosystems while preserving the interpretability needed for high-stakes trading (Sarin et al., 2024). Moreover, predictive time-series transformers are increasingly used by private agents to forecast market dynamics, such as NFT prices, by integrating macroeconomic factors to reduce portfolio risk (Giri et al., 2025).

While Agentic AI holds immense potential, its deployment introduces profound theoretical and governance challenges that elevate the discourse of IS and legal scholarship. A fundamental challenge stems from the inherent property of *Strong Emergence* in generative systems, in which the AI’s overall behavior is not directly derivable from its components (Storey et al., 2025). Unlike traditional algorithms that operate on explicit, deterministic rules, Agentic AI relies on stochastic generation and LLMs’ reasoning capability. When multiple autonomous agents interact, communicate, and dynamically adapt to produce an outcome, it becomes incredibly difficult to assign responsibility for errors or unintended consequences, creating a profound *attribution gap* (Sapkota et al., 2026). The integration of agentic AI into FinTech data governance also fundamentally reshapes institutional resilience and socio-technical interaction patterns. A key development is the interaction between AI and blockchain to enhance systemic resilience (Yu et al., 2026). By integrating multi-agent evolutionary game models, this approach reduces agency costs, improves demand forecasting, and enhances credit assessment accuracy in decentralized financial ecosystems. Beyond structural resilience, agentic AI significantly transforms human-machine interaction in *phygital* service ecosystems (Roederer et al., 2026). In these settings, agentic AI acts as an autonomous third agent and influences affective and relational outcomes for employees and customers. In addition, industries use Agent-Based Simulation (ABM) to model engagement and shifts in epistemic authority in the DeFi space (Giannakopoulos et al., 2026). These changes also reach the organisational side of governance: research on information governance shows that its success depends on factors such as user expertise, funding, technology, organisational facilities and security (Muhammad et al., 2022), and agentic AI reshapes several of these at once.

## 2.3 Generative Sociotechnical Systems Theory

The deployment of highly autonomous Agentic AI in FinTech is not just a software engineering challenge; it also creates a complex sociotechnical system that fundamentally changes how technology, people, processes, and societal contexts interact (Storey et al., 2025). Viewing the integration of multi-agent architectures solely from a technical perspective is inadequate, as these systems change how industries interpret regulations, assign cognitive tasks, and handle accountability. Therefore, to deeply understand how multiple, heterogeneous AI agents coordinate and evolve within high-stakes compliance environments, this study adopts Generative Sociotechnical Systems (GSS) theory as its primary theoretical lens. This theory suggests that Agentic AI must be treated as an active, integrated component within a broader organizational ecosystem, distinguishing it from traditional AI automation.

GSS theory is built upon three unique properties that dictate how these advanced systems operate within an organization (Figure 1). In a multi-agent environment, the system's overall behavior cannot be directly inferred from the properties of its individual agents. When multiple AI agents interact, reason, and share memory stochastically, they can produce complex, unpredictable behaviors that can't be foreseen by analyzing a single agent (Dao, 2025). This unpredictability causes the attribution gap, making system control difficult and risking harmful, non-compliant decisions that can disadvantage actors and the organization. This is characterized as the *Strong Emergence* of AI agents in GSS theory (Storey et al., 2025).

Another characteristic of AI agents, *Generative Novelty*, refers to the agentic system’s capacity to produce unique, expected, and unexpected outputs from transformative training data (Storey et al., 2025). In FRC management, generative novelty enables agentic AI to move beyond static retrieval to synthesize new compliance insights and autonomously create novel links between distant regulatory clauses or statutes that humans might have missed. The third AI agent character in GSS theory, *Systemic Inputs and Outputs*, emphasizes that the agentic ecosystem’s capacity to process large datasets and produce coherent outputs, such as compliance reports or decision pathways, rather than isolated data. It highlights the Agentic AI system’s dependence on curated, unbiased data and environmental feedback loops to safely incorporate outputs into reliable workflows.

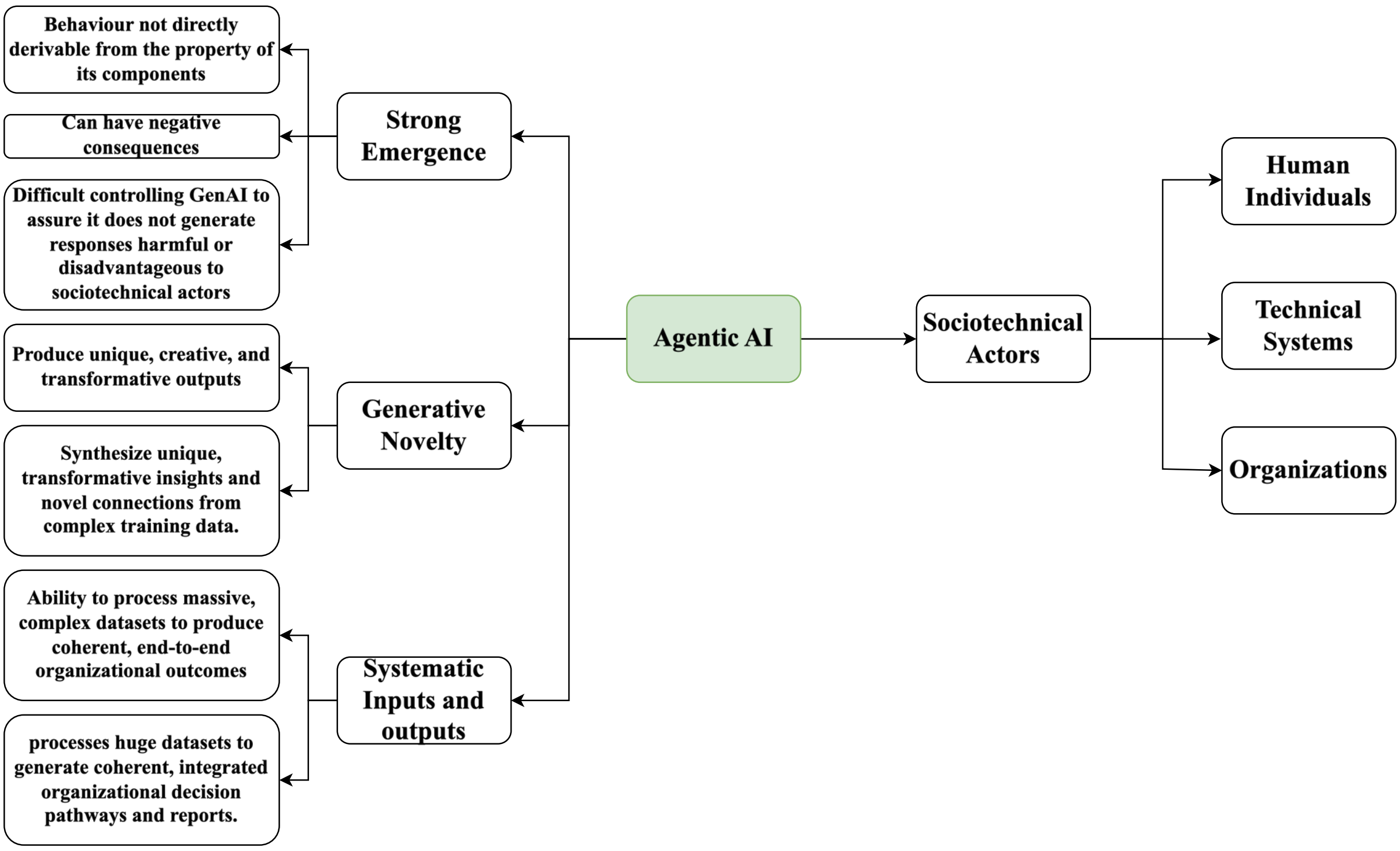

Figure 1: Agentic AI properties according to Generative Sociotechnical System Theory (adopted from Storey et al., 2025)

## 2.4 The AI Agents Research Agenda

As industries increasingly deploy Agentic AI to benefit from its autonomy, there is a pressing need for research projects to design purposeful and innovative IT artifacts that address the complexities of real-world organizational settings (Pan et al., 2025). Due to the strong emergence inherent in agentic AI systems, multi-agent interactions can generate unpredictable behaviors that are difficult to manage, risking negative or harmful outcomes. (Storey et al., 2025). Therefore, a design research objective is to embed internal control mechanisms in agentic AI systems to safely govern their outputs. This artifact structures a multi-agent environment around a MARL loop that controls agent behavior through feedback and penalties for hallucinations, managing unpredictability risks.

The introduction of Agentic AI fundamentally changes the human experience in the workplace. Since AI agents can perceive the environment, reason, and act independently, they are increasingly able to function as cognitive duplicates or even fully replace human decision-makers in certain workflows (Pan et al., 2025). This ability causes a major shift in knowledge dominance, handing important evaluation tasks to algorithmic agents and deeply redistributing organizational control (Chalmers et al., 2026). Consequently, this shift generates severe socio-economic impacts on human workers. As industries reengineer workflows to incorporate AI agents, there is a visible reduction in junior and entry-level roles, which diminishes crucial mentorship and career progression opportunities and fuels automation anxiety and fears of job displacement (Chalmers et al., 2026). Furthermore, ongoing interaction with and dependence on highly autonomous systems can cause technostress and reduce digital agility (Issa et al., 2024).

To address the psychological toll and humans’ natural reluctance to fully delegate high-stakes workflows to opaque algorithms, industries must actively redesign their internal processes to enable employees to work alongside AI agents (Pan et al., 2025). The *Human-AI-Configuration* setup must be intentionally designed to ensure meaningful human oversight.

This process redesign requires establishing new Key Performance Indicators (KPIs) to measure AI effectiveness and creating explicit Standard Operating Procedures (SOPs) for handling scenarios when AI agents fail to perform. Crucially, these redesigned processes must give human operators clear cues, like transparent reference provenance in the agentic AI system, so users can quickly spot malfunctions, assess AI reasoning, and intervene before errors cascade.

Ultimately, addressing these design and sociotechnical challenges will unlock profound business value. Instead of acting as reactive tools for isolated tasks, coordinated Agentic AI can facilitate comprehensive, end-to-end business process automation, enabling systems to independently monitor, plan, and execute open-ended objectives (Shinkle et al., 2026). In the highly regulated FinTech sector, adopting a coordinated multi-agent architecture can significantly decrease computational overhead compared to large monolithic models, reduce inference costs, and enable small and medium-sized enterprises (SMEs) to access high-level regulatory intelligence (Miah, 2022; Yordanova & Hristozov, 2025). Data-driven methods already create such value in other industries: machine learning turns raw data into insights that empower decision-makers (Sabharwal & Miah, 2022), and pattern mining of tourist preferences helps tourism businesses improve their competitive advantage (Islam et al., 2021). By effortlessly managing the manual, complex interpretation of unstructured regulatory data, Agentic AI can transform human workers from simple data handlers into strategic, high-level supervisors, helping industries achieve unmatched operational efficiency and flexible decision-making (Chalmers et al., 2026).

# 3. Design Science Research Methodology

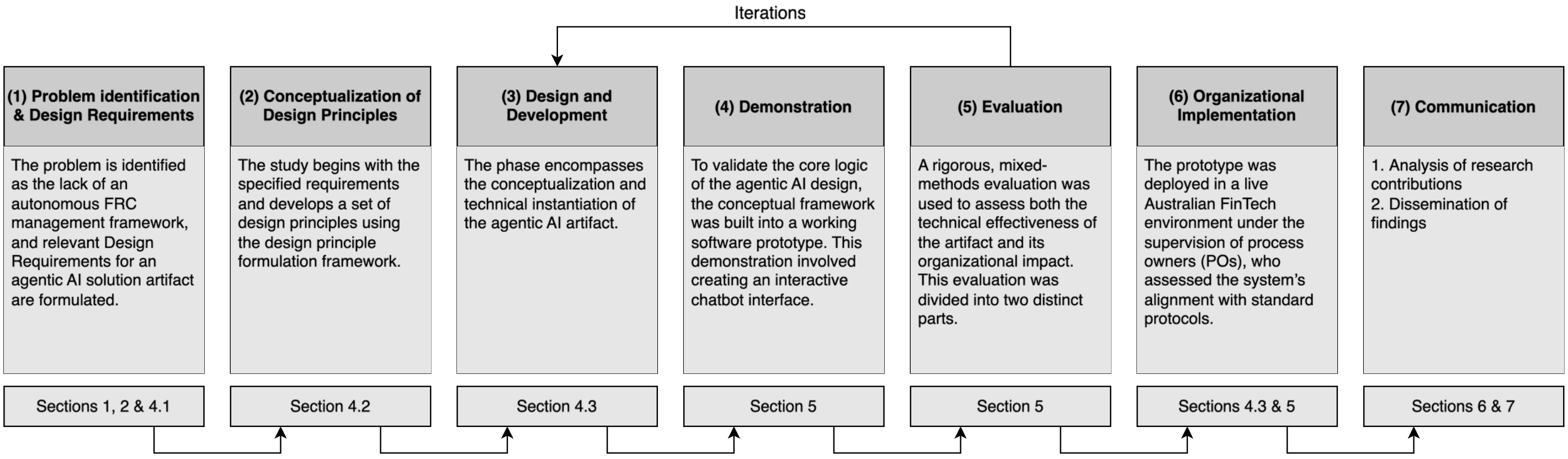

Figure 2: modified seven-phase guideline for DSR Methodology

DSR serves as the methodological framework for this study, as it is uniquely suited to addressing complex, real-world *wicked problems* in the Decision Support System (Miah et al., 2006) by creating purposeful and innovative IT artifacts (Hevner et al., 2004). Such artifacts vary widely, from a knowledge graph model for dementia research built through three designed phases (Fahd et al., 2022) to a new business data science degree programme designed and evaluated with a design-based research approach (Miah, Solomonides, et al., 2020). Yet design science remains underused in some data-intensive fields; a content analysis of 52 healthcare analytics studies found that few of them used it to develop their solutions (Miah, Gammack, et al., 2020). This study instantiates an *Adaptive Tri-agent Agentic AI Framework utilizing a Complexity-Based Routing* model as a functional software prototype designed to computationally assist FinTech industries in navigating highly complex regulatory landscapes. The artifact is TRIAG (Tri-Reinforced Infused Generative Agents), whose core multi-agent architecture and first evaluation are reported in Sheikh and Miah (2026); this paper extends it with complexity-based routing and derives from it design requirements, principles and features for agentic AI in FinTech data governance. While the traditional DSR methodology (Peffers et al., 2007) relies on a six-phase process, this study introduces a modified seven-phase guideline (Figure 2). This extension ensures stakeholder alignment, operational rigor, and compliance with strict financial security requirements through a separate implementation phase. Descriptions of the DSR methodology phases can be found in Figure 3.

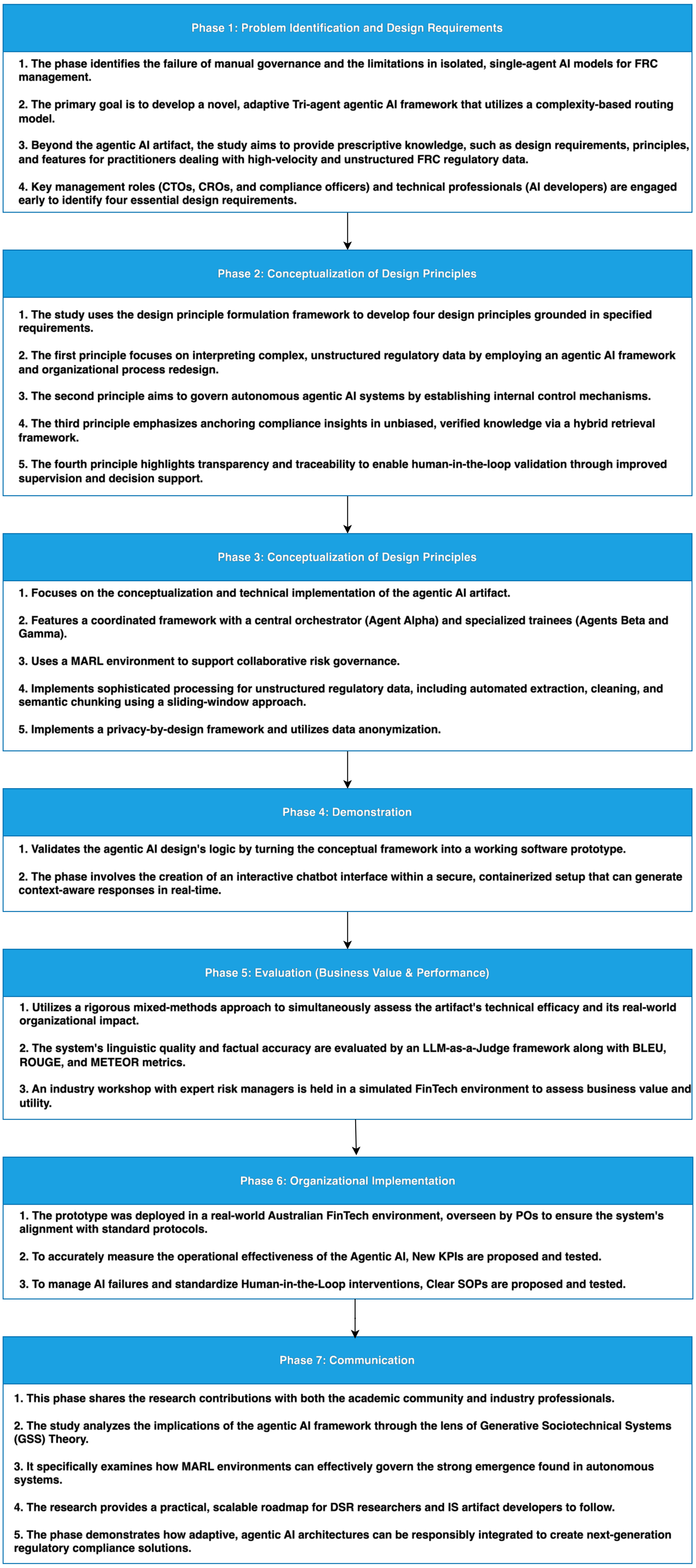

Figure 3: Descriptions of DSR methodology phases

# 4. Agentic AI Solution

## 4.1 Design Requirements

In terms of the design requirements (Table A1), the agentic AI system should be able to process and interpret unstructured, heavy-tailed regulatory data through collaborative analytical workflows. Traditional ML and single-agent models often struggle with the unstructured, semantically complex nature of regulatory compliance texts, operating mainly in isolation and unable to navigate dynamic FinTech ecosystems. Because interpreting complex regulations such as APRA, AUSTRAC, Basel III, and others requires diverse cognitive skills, the agentic AI must process large volumes of unstructured text through coordinated, specialized workflows.

Second, the agentic AI system should be able to safely govern autonomous AI interactions to mitigate unpredictable algorithmic behaviors and systemic risks. The integration of highly autonomous AI agents introduces significant risks due to strong emergence, where interacting agents create complex, unpredictable behaviors that cannot be foreseen by analyzing individual agents alone. Therefore, a key requirement is to incorporate active internal control and governance mechanisms to dynamically evaluate, penalize, and correct unpredictable or harmful behaviors before decisions are made.

Third, the agentic AI system should be able to anchor generative compliance insights in unbiased, verified ground-truth knowledge. While GenAI models have advanced reasoning abilities, their dependence on probabilistic token generation makes them very prone to hallucinations, plausible yet factually wrong outputs. Because financial regulatory compliance enforces a zero-tolerance policy toward fabricated legal statutes, the system cannot rely solely on AI agents’ parametric memory. Instead, the system must constantly base its reasoning and output generation on a verified, factual database of legal rules to eliminate noise and ensure high accuracy recall.

Fourth, the agentic AI system should provide transparent, traceable decision provenance to facilitate human-in-the-loop validation. Financial regulators and stakeholders need interpretability to evaluate how automated decisions are made. Consequently, the system must produce explainable outputs with transparent reference provenance, explicitly allowing human compliance officers to verify the agentic AI’s logic. This guarantees that the agentic AI system acts as a cooperative decision-support partner instead of an opaque, autonomous substitute.

## 4.2 Design Principles

To translate the specific requirements of the agentic AI artifact into generalized, reusable prescriptive knowledge for the broader IS and DSR communities, this section formalizes a set of design principles (DPs). In the IS discipline, design principles serve as emerging design theories that guide the creation of a range of artifacts to address a specific category of problems. For example, goal-directed interaction design principles guided a conceptual learning management system whose design knowledge meets correctional officers' contextual learning needs (Sabharwal et al., 2023). To ensure theoretical rigor, the study uses the formal structure of a design principle proposed by Gregor et al. (2020), which organizes each principle around the interaction of actors, context, mechanisms, and rationale.

By abstracting the design requirements, the study introduces four Agentic AI principles tailored for deploying autonomous multi-agent systems in high-stakes FinTech environments. These principles are elaborated in Table A1in Appendix.

To address the first design requirement (i.e., processing and interpreting unstructured, heavy-tailed regulatory data), the corresponding design principle should direct how specialized agents coordinate to reduce human interpretive overload. In a dynamic FinTech industrial environment, the volume of global regulatory policies exceeds the processing capacity of monolithic models or isolated human analysts. Consequently, the study proposes the principle of distributed agentic AI orchestration and process redesign (DP1). This principle guides implementers to use a Centralized Training with Decentralized Execution (CTDE) architecture (Pei et al., 2025). Distributing distinct analytical roles among similar agents will make the system a joint cognitive entity. The principle calls for a balance of epistemic authority between humans and machines, requiring new organizational workflows and agent-specific KPIs to measure value.

To address the second design requirement (i.e., governing autonomous AI interactions to mitigate systemic risks), the design principle must focus on controlling the strong emergence inherent in agentic AI ecosystems. Accordingly, the study formulates the principle of internal governance for safe and unbiased autonomy (DP2). This principle requires implementing an internal control mechanism structured as a collaborative agentic MARL loop. A reward-based feedback loop will act as a governance system that penalizes hallucinations and logical errors.

To address the third design requirement (i.e., anchoring generative insights in verified ground-truth knowledge), the design principle should focus on eliminating the probabilistic risks associated with ungrounded LLMs. Accordingly, the study proposes the principle of hybrid retrieval for dense and representative regulatory text (DP3). This principle guides implementers to employ a dual-path Retrieval-Augmented Generation (RAG) pipeline (Lewis et al., 2020). This mechanism will combine dense semantic vectors with sparse lexical indexing for precise keyword matching. The knowledge base should be regularly audited to ensure that agentic AI systems’ reasoning is grounded in factual legal truth.

To address the fourth design requirement (i.e., providing transparent decision provenance), the design principle must address the attribution gap regarding legal liability and accountability in autonomous systems. Accordingly, the study proposes the principle of human-centric decision support and redefined supervision (DP4). This principle guides system developers to offer transparent, traceable reference provenance for all agentic AI insights through an interactive interface. The mechanism should be backed by the creation of new SOPs that will establish clear protocols for human intervention. The reason is that, while agentic AI functions as an effective collaborative partner, human supervisors ultimately bear the legal and ethical responsibility for systemic outcomes. Clear provenance and predefined triggers will help industries balance autonomy with human accountability.

## 4.3 Design Features and Architecture

This section maps the abstract Design Principles (DPs) developed earlier into a specific technical implementation for the agentic AI framework architecture. The narrative shifts from conceptual requirements to technical execution, detailing components designed to help FinTech industries navigate changing regulations. The study identified eight key Design Features (DF1–DF8) that implement the artifact's capabilities, as summarized in Table A1 and visualized in the system architecture in Figure 6.

To operationalize DP1, the agentic AI framework utilizes a CTDE architecture. This is instantiated through two key features. The first feature (DF1) manages three specialized, homogeneous AI agent entities instead of a single, monolithic model. Agent Alpha (The Orchestrator) acts as the central controller, ingesting data and dynamically breaking down complex compliance goals into sub-tasks. These tasks are assigned to Agent Beta (Regulatory

Specialist), who focuses on interpreting unstructured legal texts, and Agent Gamma (Horizon Scanning Analyst), who monitors external data streams like financial news and enforcement actions. Alpha acts as the mediator, combining their outputs to offer multi-dimensional support. The second feature (DF2) guarantees that agents can navigate the heavy-tailed characteristics of regulatory text; each agent undergoes role-specific Domain-Adaptive Pretraining (DAPT). This pretraining utilized a curated corpus of 2.4 million tokens from Australian and international regulatory agencies, enabling the agents to shift from general reasoning to compliance-level logic (Table 1 and Figure 4).

Table 1: Distribution of the Dataset of the Regulatory Institutions

| Source | Document Types | No. of Documents | Total Pages | Total Words | Processed Chunks | Average Chunk Size (tokens) |
| --- | --- | --- | --- | --- | --- | --- |
| APRA | Regulatory / Policy | 19 | 368 | 143,299 | 1,212 | 118.2 |
| ATO | Tax Compliance | 5 | 97 | 20,249 | 156 | 129.8 |
| AUSTRAC | AML / CTF | 59 | 1,136 | 229,347 | 1,901 | 120.6 |
| BASEL | Banking Standards | 10 | 572 | 253,694 | 2,059 | 123.2 |
| FATF | Global Standards | 19 | 1,350 | 547,449 | 4,757 | 115.1 |
| IOSCO | Securities | 2 | 282 | 96,764 | 876 | 110.5 |
| RBA | Monetary Policy | 1 | 65 | 14,964 | 125 | 119.7 |
| Total | Mixed | 115 | 3,870 | 1,305,766 | 11,086 | ~119.6 |

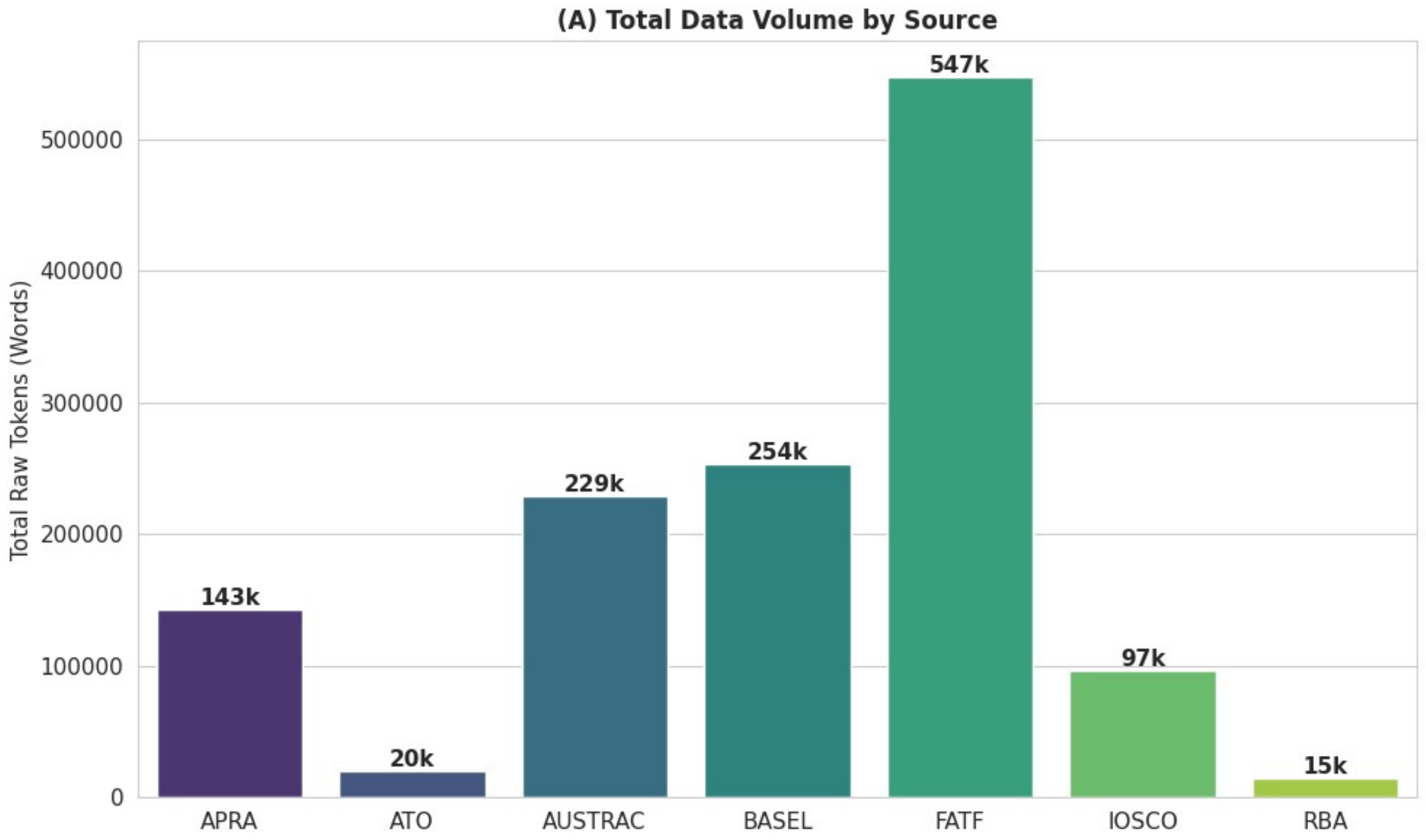

Figure 4: Distribution of data volume by regulatory sources

To instantiate DP2, the agentic AI framework embeds a reinforcement learning-based control layer. This is instantiated through two key features. The first feature (DF3) operates within a MARL loop governed by an actor-critic framework. This environment allows Agent Alpha to act as a central evaluator, monitoring agent interactions in a shared state space to identify and correct emergent misbehaviors or logic failures before they impact systemic stability. The second feature (DF4) implements global and local reward mechanisms. Agent Alpha actively governs the behavior of the trainee agents by distributing a composite reward signal, $R_{Total}$, calculated as:

$$R_{Total} = w_1 R_L + w_2 R_G$$

The Local Reward ($R_L$) measures the individual semantic alignment and factual accuracy of an AI agent’s output against ground-truth regulatory standards. The Global Reward ($R_G$) measures system-wide performance, penalizing hallucinations or logical failures that deviate from organizational safety guardrails.

To instantiate DP3, the agentic AI framework architecture employs a dual-storage hybrid RAG pipeline. This is instantiated through two key features. In the first feature (DF5), regulatory documents are initially processed through content extraction and tokenization.

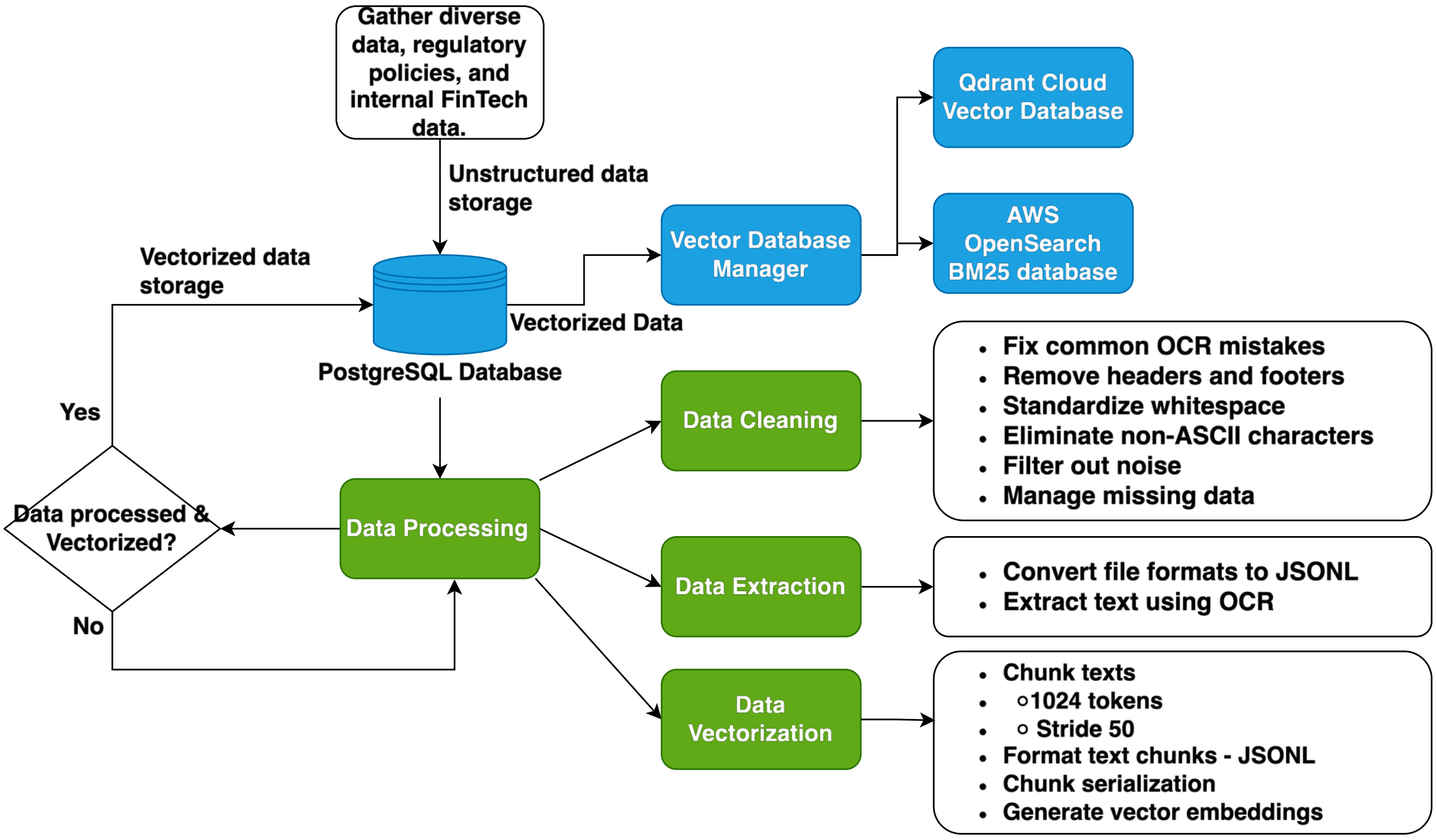

Figure 5: Data Processing Steps in agentic AI artifact design

These are stored in two specialized databases: Dense Retrieval (Qdrant), which stores vector embeddings to understand semantic meaning, and Sparse Retrieval (OpenSearch BM25), which stores lexical tokens for exact keyword matches, essential for locating specific legal terms like the Anti Money Laundering or Counter Terrorism Financing (AML/ CTF) Act (Figure 5). The second feature (DF6) implements sliding-window chunking with context saturation. The system splits text into manageable segments using a sliding window method, with a maximum of 1024 tokens and an average chunk size of 118 tokens. This is combined with context saturation tuning to give trainee agents the most relevant context without surpassing the attention mechanism’s limits, thereby reducing hallucinations.

To address DP4, the agentic AI framework architecture instantiates sociotechnical process redesign (Azizi et al., 2019) by transforming the agentic AI framework from a black box into a transparent decision-support partner (Figure 6). This is instantiated through two key features. The first feature (DF7) implements a mechanism for traceable reference origin logs. Every compliance insight provided by the system includes a traceable origin. The agentic AI system explicitly cites the regulatory source chunks it uses in its reasoning, creating an audit trail for human operators. The second feature (DF8) implements an interactive chatbot with HITL approval gates. The underlying architectures are implemented using a secure Next.js frontend and a FastAPI backend. This interface mandates a HITL *validate and release* protocol. Human POs review the agentic AI’s reasoning against their own SOPs, ensuring that human experts stay the final decision-makers on legal and ethical matters.

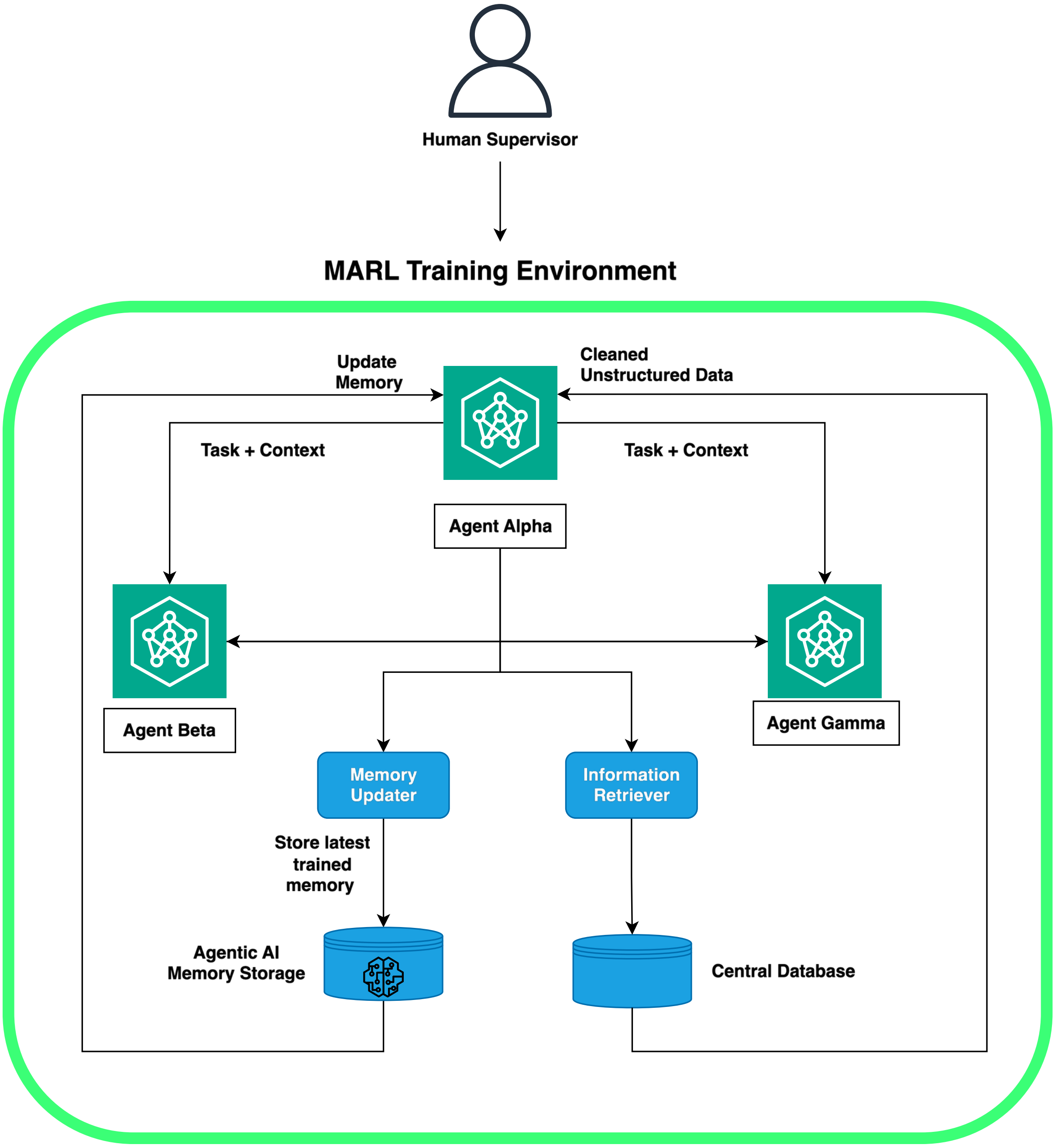

Figure 6: Agentic AI framework Architectural Overview

## 4.4 Redesigning the Human-AI Configuration: KPIs and SOPs

To ensure the effective organizational implementation of the agentic AI framework artifact and convert its computational autonomy into real business value, a formal redesign of the human-AI configuration is proposed. This redesign will implement specific KPIs to measure the agentic AI framework’s effectiveness and enforce strict SOPs to govern HITL interactions and reduce algorithmic failures (Pan et al., 2025). To continuously evaluate the performance and business value of the Agentic AI system, the following KPIs are proposed:

1. **Task Acceleration and Operational Efficiency:** Measure the reduction in cognitive workflow latency by tracking how long the agentic AI system takes to interpret complex regulatory queries relative to past manual benchmarks, such as lowering task completion times from several minutes to seconds.
2. **Algorithmic Accuracy and Hallucination Rate:** Use standardized evaluation metrics, such as BLEU, ROGUE, METEOR, to assess the accuracy of the agentic AI system’s regulatory retrieval and generation. An essential sub-metric is ongoing monitoring of the *hallucination rate* to confirm outputs strictly adhere to legal statutes and prevent the fabrication of clauses (Chelli et al., 2024).

3. **Inference Cost Reduction:** Assess the financial efficiency of the agentic AI system architecture by measuring computational cost savings from using domain-specific, specialized agents rather than costly, monolithic commercial models.

Because the unpredictable nature of agentic AI systems can lead to sub-optimal performance or systemic errors, the following SOPs are proposed to safely govern the agentic AI's autonomy:

1. **Mandatory HITL Validation Protocol:** Before finalizing or communicating any agentic AI-generated compliance strategy, risk assessment, or regulatory report to external regulators, it must undergo mandatory review by a human compliance officer. The agentic AI serves solely as a collaborative decision-support partner, making sure the human expert retains final epistemic authority and accountability.

2. **AI Failure and Escalation Protocol:** If the agentic AI system encounters a high-uncertainty scenario, produces an output below the established confidence threshold, or generates a detectable hallucination, it must immediately stop autonomous operation. The SOP requires the agentic AI to flag ambiguity and escalate the task directly to a human overseer, providing the PO with the necessary trace logs to manually resolve the compliance query.

3. **Continuous Algorithmic Feedback and Memory Update:** When a human operator corrects an agentic AI failure or rejects a sub-optimal output during the validation phase, the SOP requires that this corrective action be formally logged into the system’s event history. This feedback is then used by Agent Alpha within the MARL loop to penalize misbehavior and to update the internal agents’ shared memory, preventing similar failures in future tasks.

# 5. Iterative Development and Evaluation

Evaluating highly autonomous Agentic AI systems in a complex organizational environment requires fundamentally moving beyond traditional, isolated metrics of algorithmic accuracy (Storey et al., 2025). Because these systems exhibit strong emergence where interacting agents produce complex, unpredictable behaviors that can't be directly derived from individual components, evaluating their internal governance mechanisms is challenging. Specifically, this involves assessing the MARL loop, which safely controls, provides feedback, and aligns behaviors to prevent harmful decisions. Therefore, the evaluation is intentionally organized into a dual approach to reflect this multidimensionality. This strategy measures the system's technical efficacy, business value, workflow integration, and organizational impact on practitioners like financial risk compliance officers. The benchmark results, the cost analysis and the practitioner workshop reported below were first published in Sheikh and Miah (2026); this section revisits them to examine business value and the changes to work.

## 5.1 Summative Evaluation 1: Technical Performance and Safe Governance

To provide strong quantitative evidence that the agentic AI artifact functions reliably as a software system, the initial summative evaluation measured the artifact's ability to accurately retrieve unbiased regulations without producing hallucinations. Evaluating the generative outputs in this complex domain required an automated qualitative analysis using a curated set of compliance-specific question-and-answer (QA) pairs. The agentic AI system’s outputs were thoroughly evaluated using an LLM-as-a-Judge framework based on five strict rubric criteria: fluency, relevance, domain correctness, consistency, and factuality. The benchmarking results showed that the domain-adapted agentic AI framework significantly outperformed standard baseline models, such as LLaMA3 and the base Gemma 4 architecture. The artifact scored highest in relevance (4.810) and factuality (4.292), indicating it aligns closely with regulatory language and handles financial-sector complexity without fabricating legal statutes (Table 2).

Table 2: Agentic AI artifacts’ performance comparison against generic LLM base models

| LLM Base Models | Fluency | Relevance | Domain Correctness | Consistency | Factuality |
| --- | --- | --- | --- | --- | --- |
| llama3.2 (1B parameters) | 2.482 | 2.417 | 2.103 | 2.962 | 3.041 |
| quan (1.7B parameters) | 2.691 | 2.765 | 2.389 | 3.028 | 3.189 |
| phi3 (3.8B parameters) | 2.878 | 2.821 | 2.478 | 3.296 | 3.284 |
| llama3 (8B parameters) | 3.967 | 3.421 | 3.619 | 4.034 | 3.543 |
| mistral (7B parameters) | 4.128 | 3.257 | 3.805 | 4.098 | 3.402 |
| llama3.1 (8B parameters) | 4.209 | 3.292 | 3.842 | 4.027 | 4.063 |
| deepseek-r1 (7B parameters) | 4.062 | 3.941 | 4.021 | 4.291 | 4.427 |
| Agentic AI artifact (3x deepseek-r1-distill-qwen-1.5B in MARL loop) | 4.232 | 4.810 | 4.314 | 4.191 | 4.292 |

## 5.2 Summative Evaluation 2: Organizational Impact

Building on the technical and algorithmic effectiveness assessed earlier, this phase of evaluation converts computational success into business value centered on humans. Addressing Sub-RQ 1, this section explains how integrating the Agentic AI system changed sociotechnical workflow and daily operations in a FinTech organization.

To thoroughly assess the organizational impact of the deployed artifact, an evaluation workshop was conducted with expert FinTech compliance managers and POs. Operating within a simulated but highly authentic FinTech environment, these domain experts were assigned real-world tasks that reflected their daily regulatory challenges. These tasks involved interpreting new digital currency rules issued by AUSTRAC, summarizing complex reporting obligations related to suspicious transactions, and assessing compliance risks for hypothetical new product features. Participants completed these tasks using the interactive chatbot interface, which acted as the primary communication link to the underlying agentic AI ecosystem (Table 3).

The workshop results demonstrated significant quantitative and qualitative improvements in organizational efficiency. Participants reported that the system significantly sped up information retrieval and synthesis; specifically, finding complex reporting thresholds took *“seconds via the chatbot, compared with several minutes manually”*. Crucially, deploying this specialized architecture created substantial economic business value. By using a coordinated framework of smaller, domain-specific agents instead of large monolithic models like GPT-4o, the system reduced computational inference costs by about 96% (Table 4; Sheikh & Miah, 2026). This significant decrease in overhead cost effectively makes continuous, automated compliance monitoring accessible to SMEs, enabling them to utilize high-level regulatory intelligence that was once too expensive.

Table 3: Agentic AI artifact workshop participants’ rating

| Evaluation Factor | Participant 1 | Participant 2 | Participant 3 | Participant 4 | Participant 5 | Average Rating |
| --- | --- | --- | --- | --- | --- | --- |
| Accuracy & Relevance of Responses | 8 | 9 | 7 | 8 | 9 | 8.2 |
| Correctness & Usefulness of References | 7 | 8 | 6 | 7 | 6 | 6.8 |
| Usability & Interface Clarity | 9 | 8 | 7 | 9 | 8 | 8.2 |
| Task Completion Support | 9 | 9 | 8 | 8 | 9 | 8.6 |
| Potential for Workflow Integration | 8 | 9 | 7 | 8 | 7 | 7.8 |
| Trustworthiness & Transparency | 7 | 8 | 7 | 8 | 7 | 7.4 |

The evaluation also showed how POs viewed the redesigned SOPs required by the introduction of algorithmic actors. Participants emphasized that the agentic AI system’s ability to provide transparent, traceable reference sources, including exact citations and links alongside its answers, was the most critical factor for their acceptance of the tool. This transparent design empowers POs to quickly audit the agentic AI’s underlying logic, identify potential malfunctions, and maintain strict accountability. Making the agentic AI’s reasoning observable helps mitigate risks of strong emergence, ensuring the technology remains a reliable extension of human intent.

Table 4: Economic Cost Analysis (Inference at 1 Million Tokens)

| Model Architecture | Deployment Type | Estimated Cost / 1M Tokens | Latency (Avg) | Cost Reduction |
| --- | --- | --- | --- | --- |
| Agentic AI artifact (1.5B Distill) | AWS Fargate (CPU/Small GPU) | ~$0.20 | 210 ms | Baseline |
| GPT-4o (Commercial) | OpenAI API | ~$5.00 | ~450 ms | -96.0% |
| Llama-3-70B | Self-Hosted (AWS G5 Instance) | ~$7.50 | 180 ms | -97.3% |
| Compliance Analyst | Human Labor | ~$500.00+ | Minutes/Hours | >99.9% |

Finally, observing the participants’ interactions offered crucial insights into the human emotional response to AI autonomy and the changing dynamics of epistemic authority. The analysis showed that despite the system’s high technical accuracy and the strong internal governance (MARL) mechanisms actively penalizing errors, participants consistently saw the agent mainly as a decision-support tool rather than an independent decision-maker. Due to the severe legal risks and strict regulatory environments in the FinTech sector, human experts were understandably hesitant to fully delegate control over high-stakes compliance decisions. Instead, they prioritized performing their required HITL validation before finalizing any actions. This response demonstrates an important theoretical point: true business value in complex sociotechnical systems is not gained by replacing human workers with autonomous machines, but by intentionally redefining their supervisory roles, elevating humans to strategic overseers who can safely and effectively manage algorithmic authority.

# 6. Discussion

This study aimed to design, develop, and evaluate a novel adaptive, agentic AI artifact to assist FinTech industries in navigating the complex challenges of FRC management. The research successfully instantiated a tri-agent framework utilizing a complexity-based routing model, a novel architectural contribution to the IS domain that automatically switches agent capabilities between two and three specialized agents based on specific user requirements. Utilising DSR methodology, we evaluated advancements in both the theoretical problem-solution spaces and practical business value. The knowledge generated is evaluated based on its theoretical advancements (expanding the problem and solution spaces) and its practical applicability (delivering business value and mitigating sociotechnical risks).

## 6.1 Theoretical Implications: The Problem and Solution Space of Agentic AI

In the IS discipline, DSR contributions systematically expand the problem space, the understanding of real-world phenomena, and the solution space, as well as the prescriptive principles developed to address them. A foundational theoretical contribution of this study is the grounding of its Design Requirements (DR1-DR4) in the empirical problem domain through early engagement with Chief Risk Officers and compliance practitioners, ensuring that the resulting artifact addresses documented deficiencies in existing FRC workflows.

This study greatly enhances the theoretical understanding of Agentic AI by analyzing it through GSS Theory (Storey et al., 2025). Instead of viewing agentic AI only as a technical or predictive tool, it is seen as an active, integrated part of a complex organizational ecosystem. This research redefines the core properties of these systems: strong emergence, in which interacting agents create complex behaviors that cannot be derived from individual components, and generative novelty, which is not merely algorithmic bugs but systemic sociotechnical vulnerabilities. This unpredictability fundamentally disrupts traditional organizational control, leading to a significant attribution gap regarding legal liability, accountability, and the ethical delegation of epistemic authority. The study addresses the speed gap between rapid AI financial innovation and human processing, which causes cognitive biases and challenges market rationality.

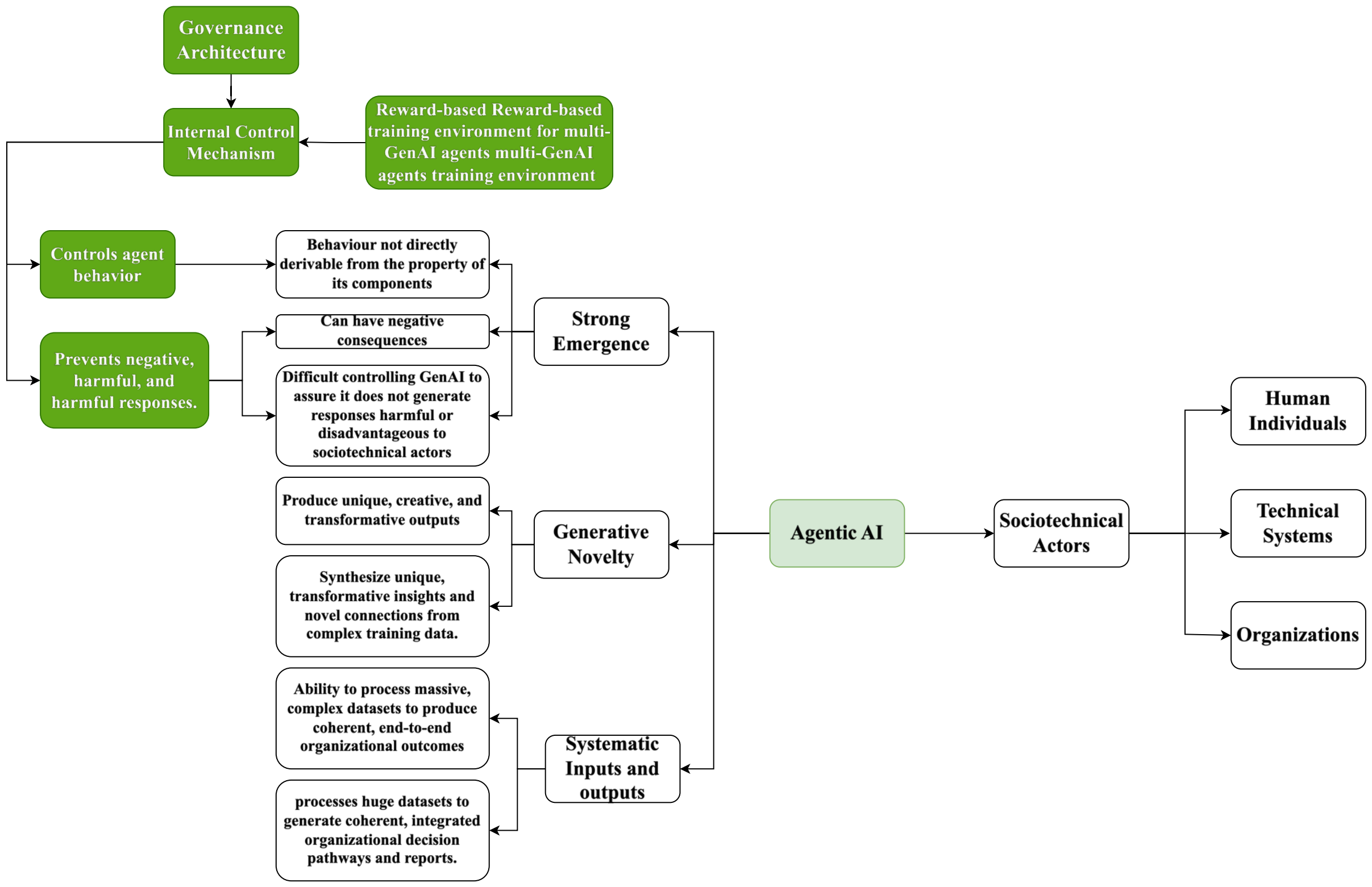

Figure 7: Theoretical contribution to GSS theory by agentic AI artifact design

A significant theoretical breakthrough is the integration of internal control mechanisms within GSS theory to manage these emergent behaviors (Figure 7). Using DP2 (Internal Governance), the study shows how a MARL loop and dual reward structures can mathematically align agent interactions with organizational safety. This framework offers a vital safety valve for strong emergence, ensuring that autonomous agent interactions stay within controlled, compliant limits.

To address these theoretical vulnerabilities, the study expands the IS prescriptive knowledge base within the solution space by formalizing four novel design principles (DP1-DP4). Together, these principles offer a reusable theoretical blueprint for safely governing autonomous agentic AI systems in high stakes industrial environments. DP1 directs the use of a CTDE architecture and DAPT to alleviate human interpretive overload. DP2 shows how an internal control system, created through a MARL loop, can actively govern agent interactions and heavily penalize hallucinations and other logical failures. DP3 ensures generative reasoning is anchored in dense vector and sparse lexical truth, mitigating the risk of decisions based on biased or incomplete worldviews. DP4 highlights the need to restructure the organizational Human-AI configuration by providing transparent, traceable reference provenance and requiring explicit HITL validation to effectively close the attribution gap. Ultimately, utilizing the generalized design principles, researchers and practitioners can easily control algorithmic autonomy and emergence in other high-stakes, knowledge-driven domains beyond the FinTech industry. Community healthcare is one such domain, where large-scale cloud and mobile innovations have long been designed to support public healthcare, particularly in developing nations (Miah, 2017).

The findings and artifacts developed in this study closely align with the four main thematic areas of the recently established AI Agents Research Agenda. In the area of Designing AI Agents, the research introduces a novel architectural approach: an adaptive tri-agent framework that employs complexity-based routing. This method moves beyond traditional monolithic or static multi-agent designs by allowing the system to stochastically switch its internal agent capabilities between two and three specialized agents based on the specific semantic needs of a user query, thereby enhancing both reasoning depth and computational efficiency.

Regarding the theme of Using AI Agents, the study examines the sociotechnical dynamics of human-machine collaboration in high-stakes financial settings. By analyzing the specific conditions under which compliance officers are comfortable delegating epistemic authority, the research finds that providing traceable reference provenance serves as a crucial sociotechnical link. This transparency helps establish appropriate trust, allows human experts to verify decision logic in real time, and reduces the emotional impact of automation anxiety and technostress.

The research further explores the theme of Process Redesign by showing that successfully integrating agentic autonomy requires more than just technical deployment; it demands a fundamental overhaul of organizational workflows. This study exemplifies this redesign through the development of agent-specific KPIs and SOPs that formalize the human-AI relationship. These protocols raise human compliance officers from simple data handlers to strategic supervisors, ensuring that Strong Emergence remains governed through mandatory human-in-the-loop intervention points.

Finally, the study provides empirical evidence for extracting value from AI agents, directly addressing business values in IS. The adaptive tri-agent architecture showed a significant 96% reduction in computational inference costs compared to large monolithic commercial models, effectively democratizing access to advanced regulatory intelligence. By simplifying the interpretation of unstructured heavy-tailed regulatory text, the agentic AI artifact enables industries, especially SMEs, to achieve unparalleled operational efficiency and maintain compliance standards that were previously cost-prohibitive.

## 6.2 Practical Implications: Business Value and Risk Mitigation

Addressing Sub-RQ 1, industry evaluation workshop showed that the specialized agentic AI architecture reduced computational inference costs by about 96% compared to large, monolithic commercial models, effectively making continuous, automated compliance monitoring accessible to SMEs. Furthermore, the artifact reduced the time to find complex reporting thresholds from several minutes manually to just seconds. However, true business value is achieved by overcoming the epistemic knowledge-distribution paradox in IT through a deliberate redesign of organizational workflows. Capturing this value required creating new KPIs to assess AI effectiveness and implementing SOPs to formally introduce human-AI configuration in industries.

The proposed KPIs emphasize both technical accuracy and economic practicality within industrial ecosystem. First, Task Acceleration acts as a crucial metric for operational efficiency, measuring how much the cognitive workflow delay is reduced. Second, Algorithmic Accuracy and Hallucination Rate metrics ensure strict compliance with legal standards; by employing standardized BLUE, ROGUE and METEOR measurements, the system continually monitors the factual basis of its outputs to prevent the creation of false regulatory clauses. Third, Inference Cost Reduction assesses the financial efficiency of the agentic AI architecture as a scalable alternative to the high costs of monolithic commercial models. Complementing these metrics, the study establishes strict SOPs to safely govern agentic autonomy and manage the unpredictability of strong emergence. The Mandatory HITL Validation Protocol ensures that final epistemic authority and legal accountability remain with human compliance officers, who must audit all AI-generated risk assessments before finalization. This is reinforced by an AI Failure and Escalation Protocol, which requires the system to stochastically halt autonomous operation and alert humans whenever reasoning certainty drops below established confidence thresholds. Finally, the Continuous Algorithmic Feedback protocol allows organizational learning by formally recording human corrections into the system’s event history. This feedback will be later used to update the agents’ shared memory, effectively penalizing past misbehaviors and preventing the cascade of logic errors in future workflows.

Addressing Sub-RQ 2, this study offers a strong framework for tackling four interconnected challenges related to agentic autonomy. While Agentic AI provides exceptional capabilities, its deployment introduces significant sociotechnical vulnerabilities that demand deliberate, targeted design choices. To overcome technical hurdles, the agentic AI system uses a hybrid information retrieval pipeline and complexity-based routing to consistently reduce the risks of stochastic error cascades, ensure that agentic reasoning is based on unchangeable statutory truth, and prevent the spread of logic errors. The framework strictly addresses security vulnerabilities by using a Privacy-by-Design framework to protect against increased risks like prompt injection, data poisoning, False Data Injection, and systemic DDoS or jamming attacks. Instead of sharing proprietary information with public generative models, the system manages unstructured data with secure, containerized microservices and localized dual-vector databases within a Hybrid RAG pipeline, which effectively prevents sensitive data from leaking. Ethical risks, especially those involving behavioral manipulation and the replication of algorithmic bias from historical datasets, are minimized through an internal control mechanism. This mathematical control system enables the system to actively assess and strongly penalize biased, hallucinated, or non-compliant outputs to align with strict organizational safety and regulatory standards before any action is taken.

Finally, the research tackles deep socio-economical challenges, including technostress, automation anxiety, and widespread fears of job displacement, by fundamentally redesigning the human-AI configuration and the sociotechnical workflow. To address the human factor across industries, the workflow was redesigned to focus on people, elevating them from routine data processors to high-level strategic overseers capable of auditing AI logic with quick accuracy. By providing transparent, traceable reference origins for the agentic AI output within established KPIs and SOPs, the risk of human displacement is dismissed. Importantly, the system requires HITL validation for all high-stakes decisions. This human-centered design serves as a key bridge for trust, ensuring that the shift to autonomous systems supports human agency and legal accountability rather than creating an opaque, unmanageable black box. Ultimately, this structural rule lessens automation anxiety by both psychologically and practically reinforcing that the agentic AI is a collaborative decision-support partner, not an autonomous replacement.

# 7. Conclusion

Our proposed agentic AI artifact delivered several business values while mitigating the sociotechnical risks of autonomous systems. The specialized agentic AI artifact design achieved a substantial reduction in computational inference costs compared to monolithic commercial models, enabling SMEs to incorporate similar technology into their business operations. The study also bridges the attribution gap in legal liability and accountability by equipping the system with traceable reference-provenance logs. This transparency, combined with mandatory Human-in-the-Loop (HITL) validation protocols, ensures that human compliance officers are not displaced but are instead elevated to strategic overseers.

While the design, development, and evaluation of the agentic AI artifact demonstrate significant theoretical contributions and practical business value, it is essential to acknowledge the boundaries of the current DSR project. Recognizing these limitations provides a structured roadmap for future IS and DSR researchers to advance the study of Agentic AI within high-stakes organizational contexts.

First, regarding scope constraints, the current implementation of the agentic AI artifact is solely focused on automating and managing regulatory compliance tasks within the FinTech sector. While it effectively handles the heavy-tailed, unstructured nature of regulatory policies, this specialized focus leaves other important areas of financial risk management, such as comprehensive financial auditing and complex fraud detection, unaddressed. Future versions of the artifact need to expand its analytical scope to include these interconnected financial risks, creating a truly holistic risk management ecosystem.

Second, the study recognizes the inherent technical limitations of orchestrating autonomous GenAI agents. Integrating GenAI into a MARL environment involves significant computational challenges. The training processes for MARL-driven GenAI models need further refinement, as the architecture is highly vulnerable to issues such as mode collapse, extreme hyperparameter sensitivity, and instability in reinforcement learning feedback. These factors currently require substantial computational resources and precise tuning, which could act as a barrier to seamless scalability for smaller enterprises.

Finally, as industries increasingly implement these autonomous systems, it is crucial to develop advanced theoretical frameworks to examine long-term trust dynamics, accountability, and the evolving nature of human-AI collaboration, ensuring that epistemic authority and human oversight are maintained safely in the era of Agentic AI.

**Author contributions:**
R. Sheikh- Draft manuscript preparation and experimental activities
S.J. Miah- Revising draft, reviewing methodology, project outlining, support, and funding organization

**Funding:**
The authors acknowledge HDR research funding from The University of Newcastle, Australia.

**Data availability:**
The datasets used and/or analyzed during the current study are available from the corresponding author on reasonable request.

**Ethical Declarations:**
This study involved human participants from a partner FinTech organization in an evaluation workshop. Under the Australian ethical guideline framework (Research Ethics approval University of Newcastle Record Number: H-2025-0259), the workshop was conducted with their informed consent, including permission for audio recording feedback sessions. The feedback collected was used exclusively to evaluate and refine the agentic AI artifact, maintaining participant and organizational confidentiality throughout the process.

**Competing interests:**
The authors have declared that no competing interests exist.

# Appendix A

Table A1: Design requirements, design principles, and design features

| Design Requirement (DR) | Design Principle (DP) | Design Features (DF) |
| --- | --- | --- |
| **DR1:** Process and interpret unstructured, heavy-tailed regulatory data through collaborative analytical workflows. | **DP1:** Principle of Distributed Agentic Orchestration & Process Redesign<br>**Aim, implementer, and user:** For system designers and IT developers (Implementers) to facilitate the understanding and reporting of complex compliance risks (Aim) for human compliance officers (Users), while overcoming the initial attribution gap.<br>**Context:** In dynamic FinTech environments dealing with massive volumes of unstructured global regulatory policies.<br>**Mechanism:** Employ a CTDE collaborative agentic architecture complemented by explicit business process redesigns, including the development of new KPIs for agentic AI performance measurement. | **DF1:** Tri-agent agentic AI architecture (Alpha, Beta, Gamma).<br>**DF2:** Role-specific Domain-Adaptive Pretraining (DAPT). |
| | **Enactors:** Involving specialized homogeneous Agentic AI entities and human managers who monitor these new KPIs.<br>**Rationale:** Because distributing heavy cognitive load mimics a joint cognitive system, but to achieve true business value, deploying autonomous agents requires complementary innovations in organizational processes, workflows, and culture rather than just technical deployment. | |
| **DR2:** Safely govern autonomous AI interactions to mitigate unpredictable algorithmic behaviors | **DP2:** Principle of Internal Governance for Safe Autonomy<br>**Aim, implementer, and user:** For system designers collaborating closely with data specialists and business stakeholders (Implementers) to prevent the generation of harmful, biased, or disadvantageous compliance responses and prevent potential automated cyber-risks (Aim) for FinTech industries (Users).<br>**Context:** When deploying highly autonomous Agentic AI models in high-stakes industrial environments.<br>**Mechanism:** Employ an Internal Control Mechanism structured as a Collaborative Agentic MARL loop that explicitly embeds cybersecurity constraints and is designed to minimize biases inherited from web-scraped or incomplete training data.<br>**Enactors:** Involving Agent Alpha (Central Controller/Evaluator) and the Memory Updater.<br>**Rationale:** Because Agentic AI exhibits strong emergence and autonomous capabilities that can lead to negative behaviors or replicate existing societal biases. A reward-based feedback loop acts as a governance architecture to actively penalize biases and guide agents toward organizational safety. | **DF3:** Multi-Agent Reinforcement Learning (MARL) environment.<br>**DF4:** Global and local reward mechanisms. |
| **DR3:** Anchor generative compliance insights in unbiased, verified ground-truth knowledge. | **DP3:** Principle of Hybrid Retrieval for Unbiased Grounding<br>**Aim, implementer, and user:** For system developers (Implementers) to retrieve highly accurate, contextually relevant regulatory clauses (Aim) for compliance officers (Users).<br>**Context:** When querying heavy-tailed repositories of complex legal statutes, | **DF5:** Hybrid RAG pipeline.<br>**DF6:** Sliding window chunking and context saturation tuning. |
| | acknowledging that datasets often only reflect what has been historically measured and may overlook specific demographic groups.<br>**Mechanism:** Employ a dual-path hybrid RAG pipeline that combines dense vector representations with sparse lexical indexing, ensuring the knowledge base is continuously audited to prevent the transfer of biases from older, agent-generated, or non-representative web data.<br>**Enactors:** Involving specialized vector databases and the retrieval API.<br>**Rationale:** Because regulatory compliance tasks require broad semantic understanding. Ensuring the retrieval mechanism filters out irrelevant noise while pulling from a curated, representative database mitigates the risk of the Agentic AI making decisions based on incomplete or biased worldviews. | |
| **DR4:** Provide transparent, traceable decision provenance to facilitate human-in-the-loop validation. | **DP4:** Principle of Human-Centric Decision Support & Redefined Supervision<br>**Aim, implementer, and user:** For system developers (Implementers) to ensure accountability, build appropriate trust, and manage the emotional responses of humans facing workflow replacement (Aim) for compliance managers (Users).<br>**Context:** In highly regulated financial sectors where humans must determine under what conditions they are comfortable ceding control to an autonomous agent.<br>**Mechanism:** Employ an interactive chatbot interface providing traceable reference provenance, backed by SOPs that define clear cues for when an agent malfunctions and establish exact protocols for human intervention.<br>**Enactors:** Involving the Chatbot web UI, human supervisors, and the underlying Agentic AI systems.<br>**Rationale:** Because while Agentic AI acts as a collaborative decision-support tool, humans ultimately bear the responsibility for the agent’s actions. Redefining human supervision with clear SOPs helps industries balance the high autonomy of Agentic AI with the need to intervene when the system performs sub-optimally. | **DF7:** Traceable reference provenance logs.<br>**DF8:** Interactive chatbot with human-in-the-loop approval gates. |